\documentclass[reprint,aps,prb,twocolumn,amsmath,amssymb,showpacs,preprintnumbers]{revtex4-2}

\usepackage{graphicx}[]
\usepackage{dcolumn}
\usepackage{bm}
\usepackage{multirow}

\usepackage{braket}
\usepackage{color}
\usepackage{ulem}
\usepackage{url}
\usepackage{hyperref}

\usepackage{booktabs}
\usepackage{longtable}
\usepackage{array}
\usepackage[T1]{fontenc}
\newcommand{\Full}{\ensuremath{\mathrm{F}}}
\newcommand{\Null}{\ensuremath{\mathrm{N}}}
\newcommand{\Zero}{\ensuremath{\mathrm{Z}}}
\newcommand{\Partial}[1]{\ensuremath{\mathrm{P}_{#1}}}

\begin{document}

\title{
Multipolar Aizu Classification of Ferroic Domain States
}
\author{Satoru Hayami and Rikuto Oiwa}
\affiliation{
Graduate School of Science, Hokkaido University, Sapporo 060-0810, Japan
}

\begin{abstract}
Aizu species provide a systematic framework for classifying ferroic domain states associated with symmetry lowering from a parent phase to an ordered phase.
Here, we show a multipole-resolved extension of this framework by using electric, magnetic, electric-toroidal, and magnetic-toroidal multipoles as a common symmetry basis. 
For all 1602 magnetic Aizu species, we classify multipoles up to rank three according to how many symmetry-related orientation domains are distinguished by their generic symmetry-allowed values.
This yields a unified classification into full, partial, null, and symmetry-forbidden multipoles, with partial ferroicity further resolved by the number of distinguishable domain classes.
The resulting table reproduces conventional ferroelectric, ferromagnetic, ferroaxial, and ferrotoroidic orders as low-rank cases, while extending the same framework to ferrochirality described by the electric-toroidal monopole and to higher-rank multipolar ferroic orders.
The classification further identifies the lowest multipole rank required to resolve a given domain structure and reveals domain information that can remain hidden from conventional dipolar observables.
Our results provide a unified symmetry framework for conventional, chiral, and higher-rank ferroicity and offer a systematic basis for domain-sensitive probes and symmetry-guided searches for unconventional ferroic states.
\end{abstract}

\maketitle

\section{Introduction}
\label{sec:introduction}

Ferroic phase transitions generate symmetry-related domain states that can be distinguished by spontaneous physical quantities such as electric polarization, magnetization, or strain~\cite{aizu1966possible, aizu1969possible,aizu1970possible, aizu1972electrical, aizu1973second, litvin1999classification}.
Aizu introduced a systematic group-theoretical framework for such domain structures in terms of a symmetry reduction from the parent point group $\mathcal{G}$ to the point group $\mathcal{F}$ of an oriented low-symmetry domain,
\begin{equation}
\mathcal{G}>\mathcal{F}.
\end{equation}
An Aizu species specifies not only the symmetries of the two phases but also the embedding of $\mathcal{F}$ in $\mathcal{G}$, thereby determining the number and relations of the orientation-domain states.
Within this framework, a physical quantity is full ferroic when it distinguishes all domains and partial ferroic when it distinguishes only a subset of them~\cite{aizu1970possible}.

The Aizu framework has been extended from polarization, magnetization, and spontaneous strain to toroidal moments and various macroscopic property tensors~\cite{litvin2008ferroic, schmid2008some, litvin2009tensor, litvin2014changes}.
Ferrotoroidic order itself has been developed both theoretically and experimentally as an additional ferroic degree of freedom~\cite{EdererPhysRevB.76.214404, van2007observation,Spaldin_0953-8984-20-43-434203, fiebig2016evolution, Hayami_doi:10.7566/JPSJ.84.064717, saito2018evidence, Yatsushiro_PhysRevB.105.155157}.
These developments provide a comprehensive description of conventional ferroic properties.
However, the classification is generally formulated separately for individual physical quantities or response tensors.
For unconventional ordered states, it is useful instead to organize the domain information in terms of irreducible symmetry channels.

Multipoles provide a natural basis for this purpose~\cite{Santini_RevModPhys.81.807, kuramoto2009multipole, kusunose2022generalization, hayami2024unified}.
We consider the four fundamental families of electric ($Q_{lm}$), magnetic ($M_{lm}$), electric-toroidal ($G_{lm}$), and magnetic-toroidal ($T_{lm}$) multipoles, where $l$ specifies the multipole rank ($l=0,1,2,3$ for monopole, dipole, quadrupole, and octupole, respectively) and $m=-l,\ldots,l$ labels its components~\cite{dubovik1990toroid, Hayami_PhysRevB.98.165110, Kirikoshi_PhysRevB.109.174510}.
These multipoles have been systematically classified according to their transformation properties under crystallographic and magnetic point groups~\cite{Hayami_PhysRevB.98.165110, Yatsushiro_PhysRevB.104.054412}, and more recently within collinear spin-point-group frameworks that treat spatial and spin degrees of freedom independently~\cite{ogawa2026spin}.
Conventional ferroic variables appear as low-rank members: $Q_{1m}$, $M_{1m}$, $G_{1m}$, and $T_{1m}$ describe electric polarization, magnetization, an axial degree of freedom relevant to ferroaxial order~\cite{Hlinka_PhysRevLett.116.177602, jin2020observation, hayashida2020visualization, Hayami_doi:10.7566/JPSJ.91.113702, Nasu_PhysRevB.105.245125}, and the magnetic-toroidal vector, respectively.
The electric-toroidal monopole $G_0$ is a time-reversal-even pseudoscalar associated with chirality~\cite{Hayami_PhysRevB.98.165110, kishine2022definition, Oiwa_PhysRevLett.129.116401, kusunose2024emergence, inda2024quantification}, while quadrupolar and octupolar multipoles describe symmetry breaking beyond conventional scalar and vector order parameters~\cite{hayami2016emergent, Suzuki_PhysRevB.95.094406, suzuki2018first, patri2019unveiling, pourovskii2025hidden}.

A crucial distinction is that a multipole may be symmetry allowed in the ordered phase without uniquely distinguishing its orientation domains. 
In such a case, the multipole is compatible with the symmetry of the low-symmetry phase but does not provide a one-to-one label for its domains. 
Conversely, a higher-rank multipole may retain complete information on the domain structure even when conventional dipolar quantities, such as polarization or magnetization, are absent or take identical values in different domains. 
This distinction is particularly important for complex ferroic orders in which the domain structure is characterized by quadrupolar, octupolar, or higher-rank degrees of freedom. 
It is therefore useful to separate two questions: whether a multipole is allowed by the symmetry of the ordered phase, and whether its values across the symmetry-related domains are sufficient to distinguish the full set of orientation states.

In this work, we construct a multipole-resolved classification for all 1602 magnetic Aizu species.
For each species, we classify the four multipole families $X=Q,M,G,T$ up to rank $l=3$ according to the number of orientation-domain classes distinguished by a generic symmetry-allowed multipole.
In addition to the conventional full, partial, and null classes, we explicitly distinguish symmetry-forbidden multipoles and denote a partial multipole by $\mathrm{P}_k$, where $k$ is the number of domain classes it resolves.
This provides a unified description of conventional ferroics, ferrochirality, and higher-rank hidden ferroic orders, and allows the complete classification to be used in reverse to search for symmetry reductions realizing a desired ferroic functionality.

The remainder of this paper is organized as follows.
Section~\ref{sec:classification} introduces the stabilizer-based multipolar classification of magnetic Aizu species and defines the full, partial, null, and symmetry-forbidden ferroic classes.
Section~\ref{sec:complete_classification} presents the complete rank-0--3 classification for all 1602 species and discusses the multipole-rank hierarchy, ferrochirality, and hidden and combined higher-rank ferroicity.
Section~\ref{sec:applications} discusses experimental implications of the classification, including domain-sensitive probes, conjugate perturbations for domain selection, and inverse searches for target ferroic functionalities.
Section~\ref{sec:discussion} discusses the scope and limitations of the present framework, as well as possible extensions to translation-dependent domain structures and higher-rank multipoles.
Finally, Sec.~\ref{sec:summary} summarizes the main results.
The complete classification of all 1602 magnetic Aizu species is provided in the Appendix.

\section{Multipolar classification of magnetic Aizu species}
\label{sec:classification}

\subsection{Aizu species and multipole representations}

A magnetic Aizu species is specified by a symmetry reduction $\mathcal{G}>\mathcal{F}$, where $\mathcal{G}$ and $\mathcal{F}$ are the magnetic point groups of the parent phase and a representative low-symmetry domain, respectively~\cite{aizu1970possible, litvin1999classification}.
The species depends not only on the abstract point-group classes but also on the orientation of $\mathcal{F}$ within $\mathcal{G}$.
We therefore retain the Hermann--Mauguin notation with the orientation of the symmetry elements explicitly distinguished throughout.

For a representative domain, the parent group is decomposed into left cosets as
\begin{equation}
\mathcal{G} = g_1\mathcal{F}
+
g_2\mathcal{F} +\cdots+ g_n\mathcal{F},
\qquad
g_1=E,
\label{eq:coset}
\end{equation}
where $E$ denotes the identity element of $\mathcal{G}$ and
\begin{equation}
n=[\mathcal{G}:\mathcal{F}] =
\frac{|\mathcal{G}|}{|\mathcal{F}|}
\label{eq:number_domains}
\end{equation}
is the number of orientation-domain states.
The domain generated by $g_i$ has the point group
\begin{equation}
\mathcal{F}_i = g_i\mathcal{F}g_i^{-1}.
\end{equation}
For the ferroic classification, the essential information is how a spontaneous quantity transforms under the coset representatives $g_i$.

An element of a magnetic point group is written as
\begin{equation}
g=(R,\theta),
\end{equation}
where $R\in O(3)$ is a spatial orthogonal transformation and $\theta=0$ ($1$) denotes the absence (presence) of the time-reversal operation~\cite{litvin2013magnetic}.
For $X=Q,M,G,T$, we introduce
\begin{equation}
p_X=
\begin{cases}
0,&X=Q,T,\\
1,&X=M,G,
\end{cases}
\qquad
t_X=
\begin{cases}
0,&X=Q,G,\\
1,&X=M,T.
\end{cases}
\label{eq:px_tx}
\end{equation}
A rank-$l$ multipole transforms as
\begin{equation}
D_X^{(l)}(g)
=
(\det R)^{p_X}
(-1)^{t_X\theta}
D^{(l)}(R),
\label{eq:multipole_representation}
\end{equation}
where $D^{(l)}(R)$ denotes the $(2l+1)$-dimensional $O(3)$ representation of a rank-$l$ polar spherical tensor.
The factor $(\det R)^{p_X}$ distinguishes polar and axial multipoles, while $(-1)^{t_X\theta}$ accounts for their time-reversal parity.
In particular, Eq.~(\ref{eq:multipole_representation}) yields the standard spatial-inversion and time-reversal parities of the four multipole families $Q: [(-1)^l,+1],\, M: [(-1)^{l+1},-1],\, G: [(-1)^{l+1},+1],\, T: [(-1)^l,-1]$.

We represent a rank-$l$ multipole by a $(2l+1)$-component vector $\bm{X}_l$.
For $l=0,1,2,3$, these correspond to monopolar, dipolar, quadrupolar, and octupolar sectors, respectively.
The multipoles allowed by $\mathcal{F}$ form the invariant subspace
\begin{equation}
V_{X,l}^{\mathcal{F}}
=
\left\{
\bm{X}_l
\ \middle|\
D_X^{(l)}(f)\bm{X}_l=\bm{X}_l
\quad
\forall f\in\mathcal{F}
\right\},
\label{eq:invariant_subspace}
\end{equation}
which can be obtained from the projection operator
\begin{equation}
P_{X,l}^{\mathcal{F}}
=
\frac{1}{|\mathcal{F}|}
\sum_{f\in\mathcal{F}}
D_X^{(l)}(f).
\label{eq:projection_operator}
\end{equation}
Its dimension,
\begin{equation}
d_{X,l}^{\mathcal{F}}
=
\dim V_{X,l}^{\mathcal{F}}
=
\mathrm{Tr}\,
P_{X,l}^{\mathcal{F}},
\label{eq:dim_invariant}
\end{equation}
determines whether a rank-$l$ multipole of type $X$ is symmetry allowed; $d_{X,l}^{\mathcal F}>0$ indicates the existence of at least one nonzero invariant multipole component.

For a spontaneous multipole $\bm{X}_l^{(1)}\in V_{X,l}^{\mathcal{F}}$ in the reference domain, the value in the domain generated by $g_i$ is
\begin{equation}
\bm{X}_l^{(i)}
=
D_X^{(l)}(g_i)\bm{X}_l^{(1)}.
\label{eq:domain_transformation}
\end{equation}
Thus, $V_{X,l}^{\mathcal F}$ determines whether a multipole is symmetry allowed in a given domain, whereas its transformation under the coset representatives $g_i$ determines how the multipole distinguishes the symmetry-related orientation domains.

\subsection{Stabilizer and ferroic classes}

For $d_{X,l}^{\mathcal F}>0$, we define the pointwise stabilizer of the allowed multipole subspace by
\begin{equation}
K_{X,l} =
\left\{
g\in\mathcal{G}
\ \middle|\
D_X^{(l)}(g)\bm v=\bm v
\quad
\forall\bm v\in V_{X,l}^{\mathcal{F}}
\right\}.
\label{eq:generic_stabilizer}
\end{equation}
When $V_{X,l}^{\mathcal F}$ is multidimensional, a particular multipole direction may possess additional symmetries that are not shared by generic vectors in the allowed subspace. 
By requiring $g$ to leave every vector in $V_{X,l}^{\mathcal F}$ invariant, $K_{X,l}$ eliminates such direction-dependent symmetry enhancements and is determined solely by the symmetry of the Aizu species.

Since every allowed multipole is invariant under $\mathcal{F}$,
\begin{equation}
\mathcal{F}
\subseteq
K_{X,l}
\subseteq
\mathcal{G}.
\end{equation}
The number of distinct multipole values generated among the orientation domains is
\begin{equation}
n_{X,l}
=
[\mathcal{G}:K_{X,l}],
\label{eq:nxl}
\end{equation}
with
\begin{equation}
1\leq n_{X,l}\leq n.
\end{equation}

We classify each multipole as
\begin{equation}
\begin{array}{ccl}
\mathrm{F}
&:&
K_{X,l}=\mathcal{F},
\qquad
n_{X,l}=n,
\\[2mm]
\mathrm{P}_k
&:&
\mathcal{F}\subsetneq K_{X,l}\subsetneq\mathcal{G},
\qquad
n_{X,l}=k,
\\[2mm]
\mathrm{N}
&:&
K_{X,l}=\mathcal{G},
\qquad
n_{X,l}=1,
\\[2mm]
\mathrm{Z}
&:&
d_{X,l}^{\mathcal{F}}=0.
\end{array}
\label{eq:FPNZ}
\end{equation}
Thus, F denotes a full ferroic multipole that distinguishes all $n$ orientation states, while $\mathrm{P}_k$ distinguishes $k$ classes of orientation states, with
\begin{equation}
d_{X,l}^{\mathrm{dom}} = \frac{n}{k} = [K_{X,l}:\mathcal{F}]
\label{eq:domain_degeneracy}
\end{equation}
orientation states sharing the same multipole value. 
An N multipole is symmetry allowed but domain independent, whereas a Z multipole is forbidden by the 
symmetry of the low-symmetry phase.

The distinction between N and Z is important in a complete multipolar classification.
An N multipole may be finite but carries no orientation-domain information, while a Z multipole cannot occur without an additional symmetry breaking.

For practical evaluation, the pointwise stabilizer in Eq.~(\ref{eq:generic_stabilizer}) can equivalently be obtained by testing
\begin{equation}
D_X^{(l)}(g)P_{X,l}^{\mathcal F}
=
P_{X,l}^{\mathcal F}
\label{eq:matrix_stabilizer}
\end{equation}
for every $g\in\mathcal G$, since the image of $P_{X,l}^{\mathcal F}$ is precisely $V_{X,l}^{\mathcal F}$.
For each oriented group-subgroup pair, the multipole representation in Eq.~(\ref{eq:multipole_representation}) and the projector in Eq.~(\ref{eq:projection_operator}) determine the symmetry allowance from $d_{X,l}^{\mathcal F}$ and, for $d_{X,l}^{\mathcal F}>0$, the class from the subgroup index $[\mathcal G:K_{X,l}]$ in Eq.~(\ref{eq:nxl}).
This procedure is repeated for all four multipole families and ranks $0\leq l\leq 3$.

\subsection{Example: inversion-related domains}

As a simple illustration, consider $\bar{1}>1$.
The two orientation domains are related by spatial inversion.
An inversion-odd multipole changes sign between them and is therefore full ferroic, whereas an inversion-even multipole has the same value in both domains and is classified as N.
Using the inversion parities of the four multipole families gives
\begin{equation}
\begin{array}{c|cccc}
l & Q_l & M_l & G_l & T_l\\
\hline
0 & \mathrm{N} & \mathrm{F} & \mathrm{F} & \mathrm{N}\\
1 & \mathrm{F} & \mathrm{N} & \mathrm{N} & \mathrm{F}\\
2 & \mathrm{N} & \mathrm{F} & \mathrm{F} & \mathrm{N}\\
3 & \mathrm{F} & \mathrm{N} & \mathrm{N} & \mathrm{F}
\end{array}.
\label{eq:inversion_example}
\end{equation}
This elementary example already demonstrates that symmetry allowance and ferroicity are distinct concepts and that the same Aizu species may have different ferroic characters in different multipole sectors.

\section{Complete classification and physical consequences}
\label{sec:complete_classification}

We apply the classification in Sec.~\ref{sec:classification} to all 1602 magnetic Aizu species and to the four multipole families $X=Q,M,G,T$ for $l=0,1,2,3$.
The complete classification is given in Table~\ref{tab:complete_classification} of the Appendix~\cite{litvin2014spontaneous, Hlinka_PhysRevLett.116.177602, Erb_PhysRevB.102.024110, hlinka2025magnetic}.
For each species, we list the parent group $\mathcal{G}$, the oriented subgroup $\mathcal{F}$, the number of orientation domains $n=[\mathcal{G}:\mathcal{F}]$, and the corresponding F/$\mathrm{P}_k$/N/Z classifications.
The oriented Hermann--Mauguin notation is retained because inequivalent embeddings of the same abstract subgroup can act differently on the multipole degrees of freedom.
For an overview, Table~\ref{tab:statistics} summarizes the numbers of species in each class.
The complete table is also provided as a machine-readable CSV file in the Supplemental Material to facilitate automated searches for multipolar fingerprints.

\begin{table*}[t]
\caption{
Number of magnetic Aizu species classified as full (F), partial (P), null (N), and symmetry forbidden (Z) for each multipole up to rank three.
}
\label{tab:statistics}
\centering
\begin{ruledtabular}
\begin{tabular}{c|rrrr|c|rrrr}
Multipole & F & P & N & Z &
Multipole & F & P & N & Z\\
\hline
$Q_0$ & 0   & 0   & 1602 & 0   &
$M_0$ & 90  & 418 & 212  & 882 \\
$G_0$ & 90  & 418 & 212  & 882 &
$T_0$ & 90  & 418 & 212  & 882 \\
\hline
$Q_1$ & 392 & 388 & 96  & 726 &
$M_1$ & 392 & 388 & 96  & 726 \\
$G_1$ & 300 & 523 & 167 & 612 &
$T_1$ & 392 & 388 & 96  & 726 \\
\hline
$Q_2$ & 398 & 694 & 460 & 50 &
$M_2$ & 610 & 377 & 69  & 546 \\
$G_2$ & 610 & 377 & 69  & 546 &
$T_2$ & 610 & 377 & 69  & 546 \\
\hline
$Q_3$ & 707 & 371 & 87  & 437 &
$M_3$ & 707 & 371 & 87  & 437 \\
$G_3$ & 515 & 747 & 157 & 183 &
$T_3$ & 707 & 371 & 87  & 437
\end{tabular}
\end{ruledtabular}
\end{table*}

\subsection{Global trends and rank hierarchy}

Several general trends are evident from Table~\ref{tab:statistics}.
First, higher-rank multipoles can carry orientation-domain information that is absent from lower-rank sectors.
While monopolar and dipolar quantities often distinguish only a subset of the domain manifold, quadrupolar and octupolar sectors can resolve additional orientational degrees of freedom.
Second, symmetry allowance and ferroicity are clearly distinct concepts: a substantial number of symmetry-allowed multipoles belong to the $\mathrm{P}_k$ or N class rather than F.

The rank-zero sector illustrates the role of spatial-inversion and time-reversal parity most directly.
The electric monopole $Q_0$ is totally symmetric and therefore belongs to N for all species.
By contrast, $M_0$, $G_0$, and $T_0$ can belong to F, P, N, or Z depending on the spatial-inversion and time-reversal symmetries of the Aizu species.

The rank-one sector contains the familiar ferroic quantities.
The electric, magnetic, electric-toroidal, and magnetic-toroidal dipoles, $Q_1$, $M_1$, $G_1$, and $T_1$ correspond to polarization, magnetization, ferroaxiality, and ferrotoroidicity, respectively.
Conventional ferroic classifications therefore appear as low-rank sectors of the present multipolar framework.

At ranks two and three, multipoles can distinguish orientation states that remain indistinguishable in the conventional dipolar sectors.
For example,
\begin{equation}
M_1:\mathrm{Z},
\qquad
M_2:\mathrm{F},
\label{eq:MQ_example}
\end{equation}
describes a domain structure in which a magnetic dipole is symmetry forbidden, whereas a magnetic quadrupole completely distinguishes the orientation domains.
Likewise, an octupolar multipole may provide the lowest-rank complete domain label when all rank-zero and rank-one multipoles fail to do so.

To quantify this rank hierarchy, we define for each multipole family
\begin{equation}
l_{\mathrm{min}}^{X}
=
\min
\left\{
l
\ \middle|
X_l:\mathrm{F}
\ \text{or}
\ \mathrm{P}_k
\right\},
\label{eq:lmin_family}
\end{equation}
which gives the lowest rank at which the multipole family $X$ carries any orientation-domain information.
We also define
\begin{equation}
l_{\mathrm{min,F}}^{X}
=
\min
\left\{
l
\ \middle|
X_l:\mathrm{F}
\right\}
,
\label{eq:lmin_family_full}
\end{equation}
as the lowest rank at which the family $X$ completely distinguishes all orientation domains.
Finally,
\begin{equation}
l_{\mathrm{min,F}}
=
\min_{X=Q,M,G,T}
l_{\mathrm{min,F}}^{X},
\label{eq:lmin_full}
\end{equation}
gives the lowest multipole rank, irrespective of family, that completely resolves the orientation-domain manifold.
When no full-ferroic multipole occurs for $0\leq l\leq 3$, $l_{\mathrm{min,F}}$ is left undefined within the present rank truncation.

\begin{table}[t]
\caption{
Distribution of the lowest full-ferroic multipole rank $l_{\mathrm{min,F}}$ among the 1602 magnetic Aizu species.
The columns $Q$, $M$, $G$, and $T$ give the numbers of species for which the corresponding multipole family is full ferroic
at the lowest full-ferroic rank.
Since more than one multipole family can be full ferroic at the same lowest rank, the entries in these four columns are not mutually exclusive.
The last row denotes species for which no full-ferroic multipole occurs up to rank three.
}
\begin{ruledtabular}
\begin{tabular}{c|@{\hspace{-15pt}}c|rrrr}
$l_{\mathrm{min,F}}$
& Species
& $Q$ & $M$ & $G$ & $T$\\
\hline
0 & 207 & 0   & 90  & 90  & 90  \\
1 & 675 & 341 & 341 & 261 & 341 \\
2 & 333 & 111 & 173 & 173 & 173 \\
3 & 161 & 85  & 85  & 41  & 85  \\
No F for $l\leq 3$
& 226 & -- & -- & -- & -- \\
\end{tabular}
\end{ruledtabular}
\label{tab:lminF_distribution}
\end{table}

Table~\ref{tab:lminF_distribution} shows that 207 species have $l_{\mathrm{min,F}}=0$, 675 have $l_{\mathrm{min,F}}=1$, 333 have $l_{\mathrm{min,F}}=2$, and 161 have $l_{\mathrm{min,F}}=3$.
For the remaining 226 species, no single multipole up to rank three is full ferroic.
Thus, for 494 species, corresponding to approximately 31\% of all magnetic Aizu species, complete domain information first appears in the quadrupolar or octupolar sector.
This result demonstrates that higher-rank multipoles are required to provide a complete symmetry label of the orientation-domain manifold for a substantial fraction of magnetic Aizu species.

The family-resolved counts in Table~\ref{tab:lminF_distribution} further show that the lowest-rank full-ferroic label is generally not unique.
Several multipole families may simultaneously become full ferroic at the same lowest rank, reflecting their symmetry-correlated transformation among the orientation domains.
At rank one, for example, $Q_1$, $M_1$, and $T_1$ each provide a lowest-rank full-ferroic label in 341 species, whereas the corresponding number for $G_1$ is 261.
At rank two, magnetic, electric-toroidal, and magnetic-toroidal quadrupoles each provide such a label in 173 species, compared with 111 species for the electric quadrupole.
These results emphasize that the rank hierarchy and the multipole-family character provide complementary information about how the orientation-domain manifold is encoded.

\subsection{Ferrochirality from the electric-toroidal monopole}

The electric-toroidal monopole $G_0$ provides a particularly simple example of a ferroic variable beyond conventional polarization and
magnetization.
Recent experiments have revealed phase transitions accompanied by the emergence of electronic chirality in a variety of quantum materials, including chiral charge-ordered states in kagome metals~\cite{jiang2021unconventional, Shumiya_PhysRevB.104.035131, guo2022switchable}, spontaneous electronic chiral order in the heavy-fermion compound URhSn~\cite{harima2023hidden, tabata2025successive, ishitobi2026purely}, and a staggered chiral order associated with the hidden-order phase of URu$_2$Si$_2$~\cite{Kambe_PhysRevB.97.235142, kambe2020symmetry, hayami2023chiral}.
These developments motivate a systematic distinction between the symmetry allowance of chirality and its ability to distinguish ferroic domains.
As a time-reversal-even pseudoscalar, it transforms as
\begin{equation}
\mathcal{P}G_0=-G_0,
\qquad
\mathcal{T}G_0=G_0,
\label{eq:G0_PT}
\end{equation}
and remains invariant under every proper spatial rotation~\cite{kelvin1894molecular, kelvin2010baltimore, Barron1986jacs_asymmetric_systhesis, Barron_2004, gopalan2011rotation, bousquet2025structural}. 
For a reference domain with $G_0^{(1)}\neq0$, the value in a domain generated by $g=(R,\theta)$ is therefore
\begin{equation}
G_0^{(g)} = (\det R)G_0^{(1)}.
\label{eq:G0_domain}
\end{equation}
Thus, proper spatial operations preserve the sign of $G_0$, whereas improper operations reverse it.
The two signs of $G_0$ consequently provide a natural symmetry label for opposite handedness.

Because the rank-zero pseudoscalar representation admits only the two nonzero symmetry-related values $\pm g_0$,
\begin{equation}
n_{G,0}
=
[\mathcal{G}:K_{G,0}]
\leq 2.
\end{equation}
Consequently, a nontrivial fully ferrochiral species must contain exactly two orientation domains:
\begin{equation}
G_0:\mathrm{F}
\quad\Rightarrow\quad
n=2.
\end{equation}
The two domains are then enantiomorphic and carry opposite signs of $G_0$.

For $n>2$, $G_0$ cannot distinguish the entire orientation-domain manifold.
If it separates the domains into two handedness classes while multiple orientation domains remain within each class, the corresponding classification is
\begin{equation}
G_0:\mathrm{P}_2.
\end{equation}
This situation arises naturally in magnetic systems because domains related solely by time reversal carry the same value of the time-reversal-even $G_0$.

The complete classification contains 90 species with $G_0:\mathrm{F}$ and 418 with $G_0:\mathrm{P}_2$.
These results highlight the distinction between a chiral phase, a ferrochiral domain structure, and a fully ferrochiral domain structure.
A chiral phase merely permits a finite $G_0$, whereas a ferrochiral domain structure contains symmetry-related domains with opposite signs of $G_0$.
Full ferrochirality further requires these two signs to distinguish the entire orientation-domain manifold.

\subsection{Magnetic-toroidal monopole}

The magnetic-toroidal monopole $T_0$ provides a complementary rank-zero ferroic variable to the electric-toroidal monopole $G_0$.
Recent studies have begun to identify antiferromagnetic phases and unconventional cross-correlated responses associated with $T_0$~\cite{Hayami_PhysRevB.108.L140409, kuniyoshi2026theory, kato2026electric, yamanaka2026magnetic}, most notably in the olivine antiferromagnet Co$_2$SiO$_4$~\cite{hayashida2024electric}, where electric-field-induced nonreciprocal directional dichroism has been used to detect and image time-reversal-related domain states.
Unlike the time-reversal-even pseudoscalar $G_0$, $T_0$ is a time-reversal-odd scalar,
\begin{equation}
\mathcal{P}T_0=+T_0,
\qquad
\mathcal{T}T_0=-T_0,
\label{eq:T0_PT}
\end{equation}
and is invariant under all spatial point-group operations.
For a reference domain with $T_0^{(1)}\neq0$, the value in a domain generated by $g=(R,\theta)$ is therefore
\begin{equation}
T_0^{(g)} = (-1)^{\theta}T_0^{(1)}.
\label{eq:T0_domain}
\end{equation}
Thus, all purely spatial point-group operations preserve the sign of $T_0$, whereas time reversal reverses it.

Because the rank-zero scalar $T_0$ is invariant under all spatial point-group operations and changes sign only under time reversal, its nonzero symmetry-related values are restricted to the two signs $\pm t_0$.
Accordingly,
\begin{equation}
n_{T,0} = [\mathcal{G}:K_{T,0}] \leq 2.
\end{equation}
A nontrivial fully ferroic $T_0$ therefore requires
\begin{equation}
T_0:\mathrm{F}
\quad\Rightarrow\quad
n=2,
\end{equation}
in which case the two orientation domains carry opposite signs of $T_0$ and are related by a magnetic point-group operation containing time reversal.

For $n>2$, $T_0$ cannot by itself distinguish the entire orientation-domain manifold.
If it separates the domains into two classes according to the sign of $T_0$, while several orientation domains remain within each class, the corresponding classification is
\begin{equation}
T_0:\mathrm{P}_2.
\end{equation}
The domain partition associated with $T_0$ is fundamentally different from that associated with $G_0$.
While $G_0$ is sensitive to the handedness of a domain and is unchanged by time reversal, $T_0$ is insensitive to purely spatial operations and changes sign under time reversal.
Consequently, domains related solely by time reversal have the same $G_0$ but opposite $T_0$, whereas domains related solely by spatial inversion have opposite $G_0$ but the same $T_0$.

The complete classification contains 90 species with $T_0:\mathrm{F}$ and 418 with $T_0:\mathrm{P}_2$, the same numerical counts as for $G_0$.
This equality of the total counts does not imply identical domain partitions.
Rather, it reflects the complementary transformation properties of the two rank-zero multipoles under spatial inversion and time reversal operations.
The electric-toroidal monopole $G_0$ distinguishes domains according to their handedness, whereas the magnetic-toroidal monopole $T_0$ distinguishes time-reversal-related sectors.
Together, they provide complementary rank-zero symmetry labels for magnetic orientation-domain structures.

\subsection{Hidden higher-rank and combined ferroicity}

The rank hierarchy introduced above provides a natural symmetry-based description of hidden higher-rank ferroicity.
For example,
\begin{equation}
Q_1,M_1,G_1,T_1
\in
\{\mathrm{N},\mathrm{Z}\},
\qquad
X_l:\mathrm{F},
\quad
l\geq2,
\label{eq:hidden_ferroicity}
\end{equation}
describes an orientation-domain degree of freedom that cannot be distinguished by any rank-one multipole but is completely resolved by
a higher-rank multipole.
Here, ``hidden'' refers specifically to the absence of a rank-one domain label.
It does not imply that the corresponding ordered state is experimentally inaccessible or that its microscopic order parameter is necessarily small.
In particular, an N multipole may be finite but remains identical among the orientation domains, whereas a Z multipole is symmetry forbidden.

Complete domain information also need not be encoded in a single multipole.
For two multipoles $X_l$ and $Y_{l'}$, the pointwise stabilizer of their combined domain label is
\begin{equation}
K_{X_l,Y_{l'}} = K_{X,l}\cap K_{Y,l'}.
\label{eq:combined_stabilizer}
\end{equation}
Accordingly, two multipoles that are individually partial may jointly distinguish all orientation domains when
\begin{equation}
K_{X,l}\cap K_{Y,l'} = \mathcal{F}.
\end{equation}
More generally, the domain resolution obtained from several multipoles is controlled by the intersection of their pointwise stabilizers.

Conversely, several multipoles may each be full ferroic and hence provide distinct but symmetry-correlated complete labels of the same orientation-domain manifold.
Such simultaneous full-ferroic classifications do not imply that the corresponding multipoles are independent primary order parameters.
Rather, they indicate that the same domain structure is encoded in several symmetry channels.

The present classification therefore characterizes the symmetry content of the orientation-domain manifold rather than the microscopic hierarchy of order parameters.
The lowest-rank full-ferroic multipole may arise as either a primary or a secondary quantity; within the present framework, its role is to provide the lowest-rank macroscopic symmetry descriptor that completely distinguishes the domain states.

\section{Experimental implications and inverse design}
\label{sec:applications}

The multipolar classification identifies the symmetry channels that carry orientation-domain information, rather than specifying a unique
experimental observable.
A measurable response or an external perturbation transforming in the same multipole channel can therefore serve, respectively, as a domain-sensitive probe or as a symmetry-selective field~\cite{litvin1999tensor}.

A macroscopic response tensor can generally be decomposed into irreducible multipole components.
If a measurable component transforms as $X_l$, its variation among the orientation domains is governed by the same representation as the corresponding multipole.
Consequently,
\begin{equation}
X_l:\mathrm{F}
\end{equation}
indicates that a response faithfully transforming as $X_l$ can, in principle, distinguish all orientation domains.
Likewise,
\begin{equation}
X_l:\mathrm{P}_k
\end{equation}
implies that only the corresponding $k$ domain classes can be distinguished through that channel.
By contrast, an N multipole is symmetry allowed but domain independent and therefore produces no orientation-domain contrast, whereas a Z
multipole is absent unless an additional symmetry breaking occurs.

Both linear and nonlinear responses can contain such multipolar components~\cite{Hayami_PhysRevB.98.165110, Watanabe_PhysRevB.98.245129, Yatsushiro_PhysRevB.104.054412, urru:annphys2022}.
This observation is particularly useful for unconventional ferroic states whose domain information is not encoded in conventional scalar or vector observables.
For example, a state satisfying
\begin{equation}
M_1:\mathrm{Z},
\qquad
M_2:\mathrm{F},
\end{equation}
has no symmetry-allowed magnetic dipole but can nevertheless possess a magnetic-quadrupolar quantity that completely distinguishes its orientation domains.
Such a state may therefore be invisible to bulk magnetization while remaining accessible through a response carrying a magnetic-quadrupolar
component.
A representative example is provided by collinear antiferromagnetic orders on zigzag~\cite{Yanase_JPSJ.83.014703, Hayami_doi:10.7566/JPSJ.85.053705, venderbos2025topological}, honeycomb~\cite{Ressouche_PhysRevB.82.100408, Hayami_PhysRevB.90.081115, Yanagi_PhysRevB.97.020404, Matsumoto_PhysRevB.101.224419}, or diamond~\cite{sekine2014axionic, Hayami_PhysRevB.97.024414, Winkler_PhysRevB.107.155201} structures, where the net magnetization vanishes while a higher-rank magnetic multipole can characterize the symmetry breaking.
Similarly, when
\begin{equation}
G_0:\mathrm{F},
\end{equation}
opposite ferrochiral domains are completely distinguished by the sign of the electric-toroidal monopole, which transforms as a pseudoscalar.
They may be detected experimentally through 
optical, transport, or other macroscopic responses containing the same pseudoscalar symmetry component.

Domain information need not be extracted from a single multipole channel.
If several measurable quantities are available, their combined domain resolution is determined by the intersection of the corresponding
stabilizers. 
Thus, two responses associated with individually partial multipoles can jointly distinguish all orientation domains when their common
stabilizer reduces to $\mathcal{F}$.
This provides a systematic route to combining complementary measurements when no single experimentally accessible quantity is full ferroic.

The same symmetry principle can be applied in reverse to domain selection.
For a multipole $X_{lm}$, we introduce a generalized conjugate perturbation through
\begin{equation}
\mathcal{F}_{\mathrm{int}} = -\sum_m h_{lm}^{X}X_{lm}.
\label{eq:conjugate_field}
\end{equation}
For electric and magnetic dipoles, the corresponding conjugate fields are the ordinary electric and magnetic fields.
For higher-rank multipoles, depending on the symmetry channel, the required perturbation may instead be realized by strain~\cite{patri2019unveiling, voleti2023probing, zeng2026piezochiral, oiwa2026piezoaxial}, spatial gradients of external and magnetic fields~\cite{yamanaka2025nonlinear, oike2025thermodynamic, shitade2025intrinsic, sato2026quantum, inda2026antisymmetric, sato2025orbital}, or suitable combinations of homogeneous fields~\cite{patri2019unveiling, Sorensen_PhysRevB.103.155106, hayami2025chirality}.
At the symmetry level, what matters is not the microscopic form of the perturbation but its transformation property under the parent group.

A perturbation conjugate to an F multipole can lift the degeneracy of all orientation domains according to their multipole values, whereas a perturbation conjugate to a $\mathrm{P}_k$ multipole separates them only into the corresponding $k$ classes~\cite{Manago_PhysRevB.108.085118}.
When several perturbations are applied simultaneously, the residual symmetry is controlled by
\begin{equation}
K_{\mathrm{res}} = K_{X,l} \cap K_{Y,l'}
\cap\cdots .
\label{eq:residual_stabilizer}
\end{equation}
At the symmetry level, complete selection of a single orientation domain is possible when
\begin{equation}
K_{\mathrm{res}}=\mathcal{F}.
\end{equation}
This criterion also makes clear that several partial symmetry-breaking fields may accomplish together what none of them can achieve individually.

The exhaustive classification in Table~\ref{tab:complete_classification} further enables the inverse search for target ferroic functionalities.
Rather than starting from a known symmetry reduction and determining its ferroic multipoles, one can prescribe a desired multipolar fingerprint and extract all Aizu species satisfying the corresponding conditions.
For example,
\begin{equation}
G_0:\mathrm{F},
\qquad
Q_1,M_1\in\{\mathrm{N},\mathrm{Z}\},
\label{eq:ferrochiral_filter}
\end{equation}
selects fully ferrochiral species in which neither ferroelectric polarization nor ferromagnetism provides orientation-domain information.
Similarly,
\begin{equation}
M_2:\mathrm{F},
\qquad
M_1\in\{\mathrm{N},\mathrm{Z}\},
\label{eq:MQ_filter}
\end{equation}
selects magnetic-quadrupolar ferroics for which a magnetic dipole is either domain independent or symmetry forbidden.

For a material with a known structural or magnetic transition, the symmetry-based analysis proceeds from the crystal or magnetic structure
to the identification of the parent and low-symmetry magnetic point groups $(\mathcal{G},\mathcal{F})$, followed by the corresponding Aizu
species and, finally, the multipolar classification $X_l:\mathrm{F},\mathrm{P}_k,\mathrm{N},\mathrm{Z}$.
The oriented embedding of $\mathcal{F}$ in $\mathcal{G}$ must be retained throughout this procedure, since distinct embeddings of the same abstract subgroup can yield different invariant multipole spaces and hence different ferroic classifications.

Such an inverse search yields a symmetry-filtered set of candidate transitions rather than a prediction of a large observable response or
of practical switchability. 
The present classification determines which symmetry channels can distinguish or select the orientation domains, but it does not determine
the magnitude of the corresponding multipole, the strength of its coupling to an external perturbation, the domain-wall energy, or the
kinetics of switching. 
Microscopic calculations and experiments are therefore required to identify the most effective conjugate field and the most sensitive domain-resolved observable for a given material.

\section{Discussion and outlook}
\label{sec:discussion}

The present construction recasts the conventional Aizu classification in terms of irreducible multipole symmetry.
Its principal advantage is that electric, magnetic, electric-toroidal, and magnetic-toroidal degrees of freedom are treated within a common representation-theoretical framework and on an equal footing from monopolar to octupolar sectors.
Conventional ferroelectricity, ferromagnetism, ferroaxiality, ferrotoroidicity, and ferrochirality thereby emerge as particular low-rank manifestations of a broader multipolar hierarchy.
At the same time, the systematic appearance of full-ferroic quadrupolar and octupolar channels shows that higher-rank multipoles are not merely a formal extension of conventional ferroic variables, but can provide the lowest-rank symmetry descriptors capable of fully resolving the orientation-domain manifold.

The multipole rank should not, however, be identified with the rank or complexity of the microscopic primary order parameter.
A higher-rank ferroic multipole may arise as a secondary quantity induced by a more fundamental instability, whereas a microscopically complex ordered state may generate a low-rank multipole that already distinguishes all orientation domains.
Likewise, several multipole channels may simultaneously provide complete labels of the same domain structure without representing independent primary order parameters.
The present classification therefore characterizes the symmetry content of the equilibrium orientation-domain manifold and should be viewed as complementary to a Landau analysis of the microscopic instability and order-parameter energetics.

The present framework also provides useful information for ordered systems in which no high-symmetry parent phase is experimentally accessible or thermodynamically stable.
In particular, the invariant multipole subspace $V_{X,l}^{\mathcal F}$ and its dimension in Eqs.~(\ref{eq:invariant_subspace}) and (\ref{eq:dim_invariant}) are determined solely by the magnetic point group $\mathcal F$ of the ordered state.
Thus, symmetry-allowed and symmetry-forbidden multipoles can be identified even in the absence of an actual symmetry-breaking phase transition.
By contrast, the distinction among the F, $\mathrm{P}_k$, and N classes requires a reference group that specifies the symmetry relations among the orientation states.

When a physically justified reference group $\widetilde{\mathcal G}\supsetneq\mathcal F$ relates a set of equivalent orientation states, the same stabilizer construction can be applied to their group orbit, irrespective of whether a thermodynamic phase with symmetry $\widetilde{\mathcal G}$ is actually realized.
For example, even in the absence of an accessible achiral parent phase, two symmetry-equivalent enantiomorphic states can be distinguished by the opposite signs of the electric-toroidal monopole $G_0$ when it is nonzero.
If the reference group generates only these two orientation states, $G_0$ is full ferroic.
An arbitrary supergroup, however, need not relate physically equivalent states, and the symmetry analysis alone does not guarantee that the states are experimentally accessible or switchable.
Without a physically justified reference group, the symmetry allowance of multipoles can still be determined, whereas their F/$\mathrm{P}_k$/N classification is not uniquely defined.

An important limitation of the present formulation is that it is restricted to magnetic point groups.
It consequently classifies macroscopic orientation domains but does not distinguish antiphase domains associated with lost translations, domains related to different propagation-vector phases, or other translation-dependent degrees of freedom.
A natural extension is therefore to magnetic space-group species together with finite-wave-vector multipoles, $X_{lm}(\bm q)$, which would make it possible to treat multipolar density-wave domains within the same stabilizer-based framework.
Such an extension would also provide a direct connection between the present macroscopic classification and ferroic phenomena whose domain structure intrinsically involves translational symmetry breaking.

Even within the magnetic point-group formulation, the oriented embedding of $\mathcal{F}$ in $\mathcal{G}$ is essential.
Two symmetry reductions involving the same abstract parent and subgroup classes need not have the same invariant multipole spaces if
the subgroup is embedded differently in the parent group.
They can therefore exhibit different ferroic classifications.
The oriented Hermann--Mauguin notation retained in Table~\ref{tab:complete_classification} thus contains physical information about the domain structure and is not merely a notational detail.

The tables presented here are truncated at $l=3$, whereas the stabilizer construction itself is independent of this rank cutoff.
For arbitrary $l$, the corresponding $(2l+1)$-dimensional multipole representation can be analyzed in exactly the same way.
Accordingly, $l_{\mathrm{min,F}}$ in the present work should be understood as the minimum full-ferroic rank within the restricted range $0\leq l\leq 3$. 
For species in which no full-ferroic multipole occurs within this range, a higher-rank multipole may still provide a complete orientation-domain label.
Extending the classification to higher rank would therefore clarify whether such species remain unresolved by any low-order macroscopic multipole or acquire a full-ferroic descriptor only at larger $l$.

Ferroicity in the present classification should also be distinguished from practical switchability.
An F multipole provides a complete symmetry label of the orientation domains and implies that a perturbation of matching symmetry can, in principle, lift their degeneracy. 
This symmetry statement does not determine the magnitude of the multipole, the strength of its coupling to an external perturbation, the domain-wall energy, the coercive field, pinning effects, or the kinetics of domain switching.
The present framework therefore establishes symmetry-selectability rather than material-specific switchability.
Quantitative predictions for domain control require microscopic energetics and dynamical information in addition to the symmetry classification.

Within these limitations, each Aizu species can be represented by a compact multipolar fingerprint,
\begin{equation}
\bm{\Phi}
=
\left(
\Phi_{Q_0},
\Phi_{M_0},
\ldots,
\Phi_{T_3}
\right),
\qquad
\Phi_{X_l}
\in
\{\mathrm{F},\mathrm{P}_k,\mathrm{N},\mathrm{Z}\}.
\end{equation}
Such fingerprints provide a convenient basis for automated comparison, database searches, and symmetry-based screening of candidate ferroic transitions~\cite{Nomoto_PhysRevB.109.094435}.
They can also be combined with microscopic calculations or materials databases to search for systems in which a desired multipolar domain label is not only symmetry allowed but also experimentally accessible. 
More broadly, the multipolar representation provides a common language for quantifying how orientation-domain information is distributed among symmetry channels, thereby placing conventional ferroics, ferrochiral states, and hidden higher-rank ferroic orders within a single framework.

\section{Summary}
\label{sec:summary}

We have developed a multipole-resolved classification of ferroic domain states for all 1602 magnetic Aizu species.
Electric, magnetic, electric-toroidal, and magnetic-toroidal multipoles up to rank three were classified according to the number of orientation-domain classes distinguished by their generic symmetry-allowed values.
Using the stabilizer $K_{X,l}$ of the invariant multipole subspace, the number of distinguishable domain classes is given by $n_{X,l}=[\mathcal{G}:K_{X,l}]$.
This yields a unified classification into full (F), partial ($\mathrm{P}_k$), null (N), and symmetry-forbidden (Z) multipoles.
The resulting framework unifies conventional ferroelectric, ferromagnetic, ferroaxial, and ferrotoroidic orders with ferrochirality and hidden higher-rank multipolar ferroicity.
In particular, $G_0$ naturally characterizes ferrochiral domains, while $l_{\mathrm{min,F}}$ identifies cases in which complete domain information first appears in quadrupolar or octupolar channels.

The complete classification also provides a symmetry-based basis for designing domain-sensitive probes and conjugate fields, as well as for inverse searches targeting specific ferroic functionalities.
By identifying which irreducible multipole channels carry complete or partial domain information, it helps connect the symmetry of a given Aizu species to experimentally relevant observables and control parameters.
The multipolar Aizu representation thus offers a unified framework for exploring conventional, chiral, and  hidden higher-rank ferroic domain states, and for systematically extending ferroic classification beyond the usual dipolar description.

\begin{acknowledgments}
This research was supported by JSPS KAKENHI Grant Numbers JP22H00101, JP23H04869, and JP26K22277, and by JST CREST (JPMJCR23O4 and JPMJCR2641) and JST FOREST (JPMJFR2366). 
\end{acknowledgments}

\appendix
\section{Complete multipolar classification of magnetic Aizu species}
\label{app:complete_classification}
Table~\ref{tab:complete_classification} lists the multipolar classification of all 1602 magnetic Aizu species.
The accompanying Supplemental Material file, \texttt{multipolar\_aizu\_species.csv}, contains the same data in comma-separated form: the species number, the oriented parent and subgroup symbols (\texttt{G\_tex} and \texttt{F\_tex}, in LaTeX math notation without math delimiters), the number of orientation states \texttt{n}, and the 16 multipole classifications in rank-major order $Q_0,M_0,G_0,T_0,\ldots,Q_3,M_3,G_3,T_3$.
The entries F, N, and Z have the meanings in Eq.~(\ref{eq:FPNZ}), and a partial class $\mathrm{P}_k$ is encoded as P followed by the integer $k$.

\onecolumngrid

\scriptsize
\begin{longtable}{rccr*{16}{c}}
\caption{
Magnetic Aizu species~\cite{hlinka2025magnetic}, with the ferroic classifications of electric ($Q$), magnetic ($M$), electric-toroidal ($G$), and magnetic-toroidal ($T$) multipoles up to rank 3.
Here, $n=[\mathcal{G}:\mathcal{F}]$ is the number of orientation-domain states, and $\mathrm{P}_{k}$ denotes a partial ferroic multipole that distinguishes $k=n_{X,l}=[\mathcal{G}:K_{X,l}]$ classes of orientation states.
The orientation of the symmetry elements of $\mathcal F$ relative to the standard coordinate system of $\mathcal G$ is indicated by orientation subscripts such as $|$, $-$, $+$, and $\backslash$, according to the convention of Ref.~\cite{hlinka2025magnetic}.
$\mathrm{F}$, $\mathrm{P}$, $\mathrm{N}$, and $\mathrm{Z}$ denote full ferroic, partial ferroic, null, and symmetry-forbidden cases, respectively.
Species numbering and magnetic Hermann--Mauguin notation follow Ref.~\cite{hlinka2025magnetic}.
\label{tab:complete_classification}
}\\
\toprule
No. & $\mathcal{G}$ & $\mathcal{F}$ & $n$ & \multicolumn{4}{c}{rank 0} & \multicolumn{4}{c}{rank 1} & \multicolumn{4}{c}{rank 2} & \multicolumn{4}{c}{rank 3}\\
\cmidrule(lr){5-8}\cmidrule(lr){9-12}\cmidrule(lr){13-16}\cmidrule(lr){17-20}
 & & & & $Q_0$&$M_0$&$G_0$&$T_0$&$Q_1$&$M_1$&$G_1$&$T_1$&$Q_2$&$M_2$&$G_2$&$T_2$&$Q_3$&$M_3$&$G_3$&$T_3$\\
\midrule
\endfirsthead
\toprule
No. & $\mathcal{G}$ & $\mathcal{F}$ & $n$ & \multicolumn{4}{c}{rank 0} & \multicolumn{4}{c}{rank 1} & \multicolumn{4}{c}{rank 2} & \multicolumn{4}{c}{rank 3}\\
\cmidrule(lr){5-8}\cmidrule(lr){9-12}\cmidrule(lr){13-16}\cmidrule(lr){17-20}
 & & & & $Q_0$&$M_0$&$G_0$&$T_0$&$Q_1$&$M_1$&$G_1$&$T_1$&$Q_2$&$M_2$&$G_2$&$T_2$&$Q_3$&$M_3$&$G_3$&$T_3$\\
\midrule
\endhead
\midrule\multicolumn{20}{r}{Continued on next page}\\
\endfoot
\bottomrule
\endlastfoot
1 & $\bar{1}1'$ & $11'$ & 2 & \Null & \Zero & \Full & \Zero & \Full & \Zero & \Null & \Zero & \Null & \Zero & \Full & \Zero & \Full & \Zero & \Null & \Zero\\
2 & $21'$ & $11'$ & 2 & \Null & \Zero & \Null & \Zero & \Full & \Zero & \Full & \Zero & \Full & \Zero & \Full & \Zero & \Full & \Zero & \Full & \Zero\\
3 & $m1'$ & $11'$ & 2 & \Null & \Zero & \Full & \Zero & \Full & \Zero & \Full & \Zero & \Full & \Zero & \Full & \Zero & \Full & \Zero & \Full & \Zero\\
4 & $2/m1'$ & $m1'$ & 2 & \Null & \Zero & \Zero & \Zero & \Full & \Zero & \Null & \Zero & \Null & \Zero & \Full & \Zero & \Full & \Zero & \Null & \Zero\\
5 & $2/m1'$ & $21'$ & 2 & \Null & \Zero & \Full & \Zero & \Full & \Zero & \Null & \Zero & \Null & \Zero & \Full & \Zero & \Full & \Zero & \Null & \Zero\\
6 & $2/m1'$ & $\bar{1}1'$ & 2 & \Null & \Zero & \Zero & \Zero & \Zero & \Zero & \Full & \Zero & \Full & \Zero & \Zero & \Zero & \Zero & \Zero & \Full & \Zero\\
7 & $2/m1'$ & $11'$ & 4 & \Null & \Zero & \Partial{2} & \Zero & \Full & \Zero & \Partial{2} & \Zero & \Partial{2} & \Zero & \Full & \Zero & \Full & \Zero & \Partial{2} & \Zero\\
8 & $2221'$ & $21'$ & 2 & \Null & \Zero & \Null & \Zero & \Full & \Zero & \Full & \Zero & \Full & \Zero & \Full & \Zero & \Full & \Zero & \Full & \Zero\\
\end{longtable}

\twocolumngrid
\normalsize

\bibliographystyle{apsrev}
\bibliography{ref}
\end{document}